\def\WithSupplement{1}
\documentclass[aps,prx,reprint,superscriptaddress,amsmath,amssymb,longbibliography]{revtex4-2}
\usepackage{graphicx}
\usepackage{booktabs}
\ifdefined\WithSupplement
  \usepackage{longtable}
  \DeclareMathSizes{11}{11}{8}{5}
\fi
\usepackage[T1]{fontenc}
\usepackage[colorlinks=true,citecolor=blue,linkcolor=blue,urlcolor=blue]{hyperref}
\hypersetup{pdftitle={Unconventional Magnetism at Crystal Surfaces and under Electric Fields},pdfsubject={Unconventional magnetic order and its symmetry classification}}
\newcommand{\Gsurf}{G_{\mathrm{S}(hkl)}}
\newcommand{\Gfield}{G_{\mathrm{E}(hkl)}}

\ifdefined\PRXonly
  \newcommand{\SMtable}{S1}
\else
  \newcommand{\SMtable}{\ref{tab:magndata-s1}}
\fi
\newcommand{\SMsec}[1]{\ifdefined\PRXonly#1\else\hyperref[sm:#1]{#1}\fi}
\newcommand{\SMfig}[2]{\ifdefined\PRXonly#2\else\ref{#1}\fi}
\ifdefined\WithSupplement\input{supplement/bibsetup}\fi
\begin{document}
\setlength{\dbltextfloatsep}{14pt plus 2pt minus 2pt}
\title{Unconventional Magnetism at Crystal Surfaces and under Electric Fields}
\hypersetup{pdfauthor={Ziyin Song, Zhong Fang, Hongming Weng, Xun-Jiang Luo}}

\author{Ziyin Song}
\affiliation{Beijing National Laboratory for Condensed Matter Physics,
    and Institute of Physics, Chinese Academy of Sciences, Beijing 100190, China}
\affiliation{University of Chinese Academy of Sciences, Beijing 100049, China}

\author{Zhong Fang}
\affiliation{Beijing National Laboratory for Condensed Matter Physics,
    and Institute of Physics, Chinese Academy of Sciences, Beijing 100190, China}
\affiliation{University of Chinese Academy of Sciences, Beijing 100049, China}

\author{Hongming Weng}
\email{hmweng@iphy.ac.cn}
\affiliation{Beijing National Laboratory for Condensed Matter Physics,
    and Institute of Physics, Chinese Academy of Sciences, Beijing 100190, China}
\affiliation{Condensed Matter Physics Data Center, Chinese Academy of Sciences,
    Beijing 100190, China}

\author{Xun-Jiang Luo}
\email{xjluo@hmfl.ac.cn}
\affiliation{Anhui Province Key Laboratory of Low-Energy Quantum Materials and Devices,
    High Magnetic Field Laboratory, HFIPS, Chinese Academy of Sciences,
    Hefei, Anhui 230031, China}

\makeatletter
\let\originalcontactmark\frontmatter@foot@mark
\def\frontmatter@foot@mark#1#2{%
  \ifnum#1=1\relax
    \originalcontactmark{2}{#2}%
  \else\ifnum#1=2\relax
    \frontmatter@footnotemark{1}%
    \prepdef\@FMN@list{\@TBN@opr{1}{#2}}%
    \global\let\@FMN@list\@FMN@list
  \else
    \originalcontactmark{#1}{#2}%
  \fi\fi}
\makeatother

\begin{abstract}
Compensated magnets can host nonrelativistic, momentum-dependent spin
textures, yet bulk magnetic symmetries often forbid spin polarization at
generic momenta. Here we develop a unified spin-space-group framework to
classify these textures in the bulk, on momentum planes transverse to an
electric field, and at ideal crystal surfaces. The resulting subgroup
hierarchy determines the allowed spin dimensionality, momentum parity,
and lowest-order harmonics in each independent spin channel. Applying
this framework to 1,213 symmetry-compensated magnetic structures in
MAGNDATA, we identify 850 with vanishing spin polarization at generic
bulk momenta. For primitive Miller indices up to two in absolute value,
450 of these structures allow a compensated texture on at least one
surface and 296 on at least one transverse field plane. The full survey
yields 17 distinct compensated wave patterns at surfaces and 21 on field
planes, spanning even-, odd-, hybrid-, and mixed-wave classes.
First-principles calculations for coplanar FeGe$_2$ reveal two
independent $g$-wave spin components on the Ge-terminated (001) surface
and a single $d$-wave component on (110), leading to distinct nodal
patterns in spin-dependent quasiparticle interference. In coplanar
La$_2$Co$_3$, the Co-terminated (100) surface hosts a hybrid $(p,d)$
texture, whereas an electric field normal to (100) permits only a
$p$-wave channel on the transverse momentum plane. We also derive
selection rules linking $p$- and $d$-wave textures to layer-resolved
Edelstein and spin-conductivity responses and show that magnetic
stacking controls their addition or cancellation in films. These results
establish crystal surfaces and electric fields as complementary routes
to engineer unconventional magnets and their associated responses
without changing the underlying magnetic order.
\end{abstract}
\maketitle

\section{Introduction}
\label{sec:intro}

A crystal with zero net magnetization can have spin-polarized bands at
generic momenta in the absence of spin-orbit coupling, as early
calculations for collinear antiferromagnets
showed~\cite{Noda2016MnO2,Ahn2019,Hayami2019SpinSplitting,Yuan2020,Hayami2020Multipoles,Ma2021Multifunctional,Shao2021SpinNeutral}. In a collinear
altermagnet, the signed splitting between opposite-spin bands is even in
momentum and reverses sign under a crystal operation that exchanges the spin
sublattices~\cite{Smejkal2022PRX,Smejkal2022Landscape}.
This combination has motivated proposals to use compensated magnets as
spin sources~\cite{GonzalezHernandez2021SpinSplitter,Bai2024Frontiers,Jungwirth2026Spintronics}.
Experiments on RuO$_2$-based devices have probed spin torques and
current-induced switching~\cite{Zhang2025Torque,Fan2024Switching}.
Other transport signatures of magnetic order include anomalous Hall
responses in collinear and chiral antiferromagnets~\cite{Smejkal2020CrystalHall,Zhang2017AnisotropicHall}
and a predicted Berry-curvature contribution to anisotropic
magnetoconductivity in $d$-wave altermagnets~\cite{Farajollahpour2025BerryTransport}.
In a coplanar
noncollinear magnet, time reversal followed by a $\pi$ spin rotation about
the normal to the plane of the ordered moments leaves every moment fixed.
This antiunitary spin-only symmetry makes the electronic spin components
within that plane even under $\mathbf{k}\to-\mathbf{k}$ and the normal
component odd~\cite{Song2026PRX,Hayami2020Antisymmetric,Hayami2022Mechanism}. Other symmetries can suppress the in-plane
components, leaving a purely odd-wave
texture~\cite{Hellenes2023PWave,Brekke2024,Yu2025Odd,Yamada2025,Luo2026Newton},
or allow only a single
even-wave component in the spin plane~\cite{Song2026PRX}.

For noncoplanar order, the identity is the only spin-only operation
that leaves every moment fixed. Combined spin and crystal
operations can still constrain each component's momentum dependence. In both
coplanar and noncoplanar magnets, symmetry can assign odd and even harmonics
to independent spin directions~\cite{Ryu2026Hybrid,Luo2026Parity}. We denote
such a hybrid texture by $(p,d)$ when the leading harmonics in the two
channels are $p$ and $d$, respectively. In a mixed-wave channel, odd and
even harmonics occur in the same symmetry-adapted spin component. For
example, calculations for a noncoplanar umbrella state find both $f$- and
$g$-wave contributions to $s_z$ along a low-symmetry momentum
cut~\cite{Shen2026Mixed}. The angular harmonics of the spin texture classify
unconventional magnetic orders~\cite{Liu2025Facets,Chen2026Rise}. They also classify Fermi-liquid
instabilities in the spin channel~\cite{Wu2004DynamicSOC,Wu2007FermiLiquid}
and their extensions to spin-orbit-coupled systems.

Spin space groups (SSGs) specify which independent spin transformations
accompany the spatial operations of a magnetic structure in the
nonrelativistic limit~\cite{Brinkman1966SpinSpace,Litvin1974SpinGroups,Liu2022SpinGroup}.
Spin-group methods have also been used to classify magnon bands in
collinear magnets and to distinguish
magnetic orders by their orientation relative to the
lattice~\cite{Liu2026Oriented}. The enumeration of
SSGs~\cite{Xiao2024PRX,Chen2024PRX,Jiang2024PRX} has made it possible to
classify bulk magnetic orders by their real-space spin configuration and by
the dimension, parity, and wave character of the allowed spin
texture~\cite{Song2026PRX,Luo2026Newton}. A surface or an electric field can
remove a symmetry that forbids spin polarization in the bulk, even when the
ordered moments retain their bulk arrangement.

Calculations for selected facets of collinear antiferromagnets predict $d$-
or $g$-wave surface
altermagnetism~\cite{Lange2026PRX,Hu2026Surface,Sasioglu2026Surface}, and
surface symmetry in noncollinear magnets can admit odd-wave or hybrid-parity
textures~\cite{Yu2026}. A perpendicular electric field has also been
predicted to induce switchable altermagnetic spin splitting in
two-dimensional antiferromagnets~\cite{Wang2025Field}.
Electrostatic gating can favor an odd-wave phase by shifting the
carrier filling~\cite{Kim2026Gate}, while a layer bias can reorient an
existing odd-wave texture within a fixed magnetic domain~\cite{Su2026Bias}.
Twisting antiferromagnetic bilayers can produce nonrelativistic spin
splitting~\cite{He2023TwistedBilayers,Liu2024TwistedAltermagnetism}, and
in altermagnetic bilayers and multilayers the splitting can depend on the
stacking and layer number through spin-layer coupling.
A $p$-wave magnet is predicted to induce pseudo-Ising superconductivity
in an adjacent conventional superconductor~\cite{Sun2025PseudoIsing}.
Models of $p$-wave magnets with $s$-wave pairing also support topological
superconductivity~\cite{Luo2026HiddenZeeman}.

Here we extend the bulk SSG classification to the surface Brillouin zone of
each crystal face $(hkl)$ and to the transverse momentum plane $k_\perp=0$
through the bulk Brillouin-zone center $\Gamma$ for an electric field
$\mathbf E\perp(hkl)$. The zero-field bulk SSG $G_0$ determines
the surface group $\Gsurf$ that preserves an ideal
one-sided boundary and the field group $\Gfield$ that preserves the oriented
field. A boundary further removes operations that displace it along the
normal, so $\Gsurf\subseteq\Gfield\subseteq G_0$.
In each geometry, we determine whether symmetry enforces zero net spin
magnetization and, when it does, classify the allowed spin
dimensionality, momentum parity, and lowest-order harmonics in each
independent spin channel.

We apply both classifications to 1,213 magnetic structures with
symmetry-enforced bulk spin compensation in MAGNDATA~\cite{Gallego2016},
covering all faces with primitive Miller indices $(hkl)$ satisfying
$H=\max(|h|,|k|,|l|)\leq 2$ and the corresponding normal electric
fields. Conventional collinear antiferromagnets can support surface
altermagnetism on selected facets.
Across the noncollinear parents in our survey, the allowed surface and
field-plane textures involve one to three independent spin components
and include even-, odd-, hybrid-, and mixed-wave patterns.
Symmetry reduction can also alter the wave
character of an existing bulk texture. In noncoplanar DyCrO$_3$
(entry 2.63), for example, the bulk permits a single $d$-wave spin
channel, whereas both the (001) surface and the corresponding
transverse field plane allow an additional $p$-wave term along the same
spin axis, yielding a mixed $p+d$ texture.

For coplanar FeGe$_2$, our calculated surface-projected bands and Fermi
contours show two $g$-wave spin components on the Ge-terminated (001) face
and a single $d$-wave component on the Ge-terminated (110) face.
The predicted spin-dependent quasiparticle interference contrast has
axial nodes on both faces and additional diagonal nodes on (001). A
spin-resolved measurement could test these assignments by tracking the sign
reversals around the surface-zone center. Spin- and angle-resolved
photoemission has provided evidence for $p$-wave spin polarization near the
Fermi level in EuSi~\cite{Cheng2026Nature}. Spin-selective tunneling
measurements have likewise found evidence for $d$-wave altermagnetism in the
surface layer of KV$_2$Se$_2$O~\cite{Wang2026STM,Yang2026SpinTunneling,Gu2026RealSpace}.

Surface symmetries also constrain the layer Edelstein and spin Hall
effects~\cite{Zhou2026LayerEE,Wang2025LayerSH}. On La$_2$Co$_3$(100),
the $p$- and $d$-wave components of the hybrid texture have the same
symmetries as two distinct transport coefficients. Our film calculations
resolve a time-reversal-even Edelstein spin accumulation along $y$ and
the symmetric part of the time-reversal-odd spin conductivity with spin
polarized along $z$. The latter adds across inversion-related layers
in an 11-plane film and cancels between paired layers in a 9-plane film.

This paper is organized as follows. Section~\ref{sec:symmetry} derives the
surface and normal-field SSGs along with their selection rules for spin
textures and layer-resolved transport. In Sec.~\ref{sec:survey}, we report
the MAGNDATA survey and connect the allowed surface and field-plane wave
characters to their zero-field parent orders. Finally,
Sec.~\ref{sec:materials} examines how the surface spin texture of
FeGe$_2$ varies with crystal face and how magnetic stacking affects
layer-resolved transport in La$_2$Co$_3$ films.

\begin{figure*}[t]
\centering
\includegraphics[width=\textwidth]{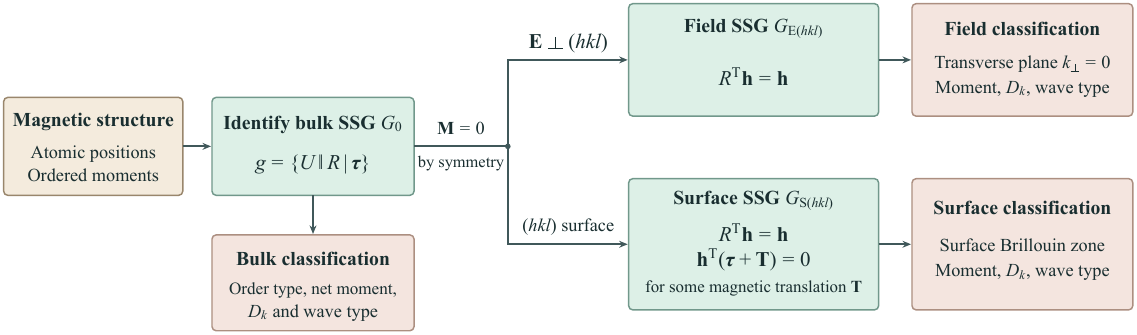}
\caption{Classification of a magnetic structure for a specified crystal
face. The operations $g=\{U\Vert R\mid\boldsymbol{\tau}\}$ of the
zero-field spin space group $G_0$ determine the parent bulk class.
For a parent with symmetry-enforced spin compensation, the upper branch
selects operations preserving $\mathbf E\perp(hkl)$ and classifies the
$k_\perp=0$ momentum plane through $\Gamma$. The lower branch selects
operations preserving the $(hkl)$ surface and classifies its
two-dimensional Brillouin zone. Here $\mathbf h$ is the Miller covector
and $\mathbf T$ is a pure magnetic lattice translation. For each
subgroup we test whether a uniform spin moment is allowed. When symmetry
enforces compensation, $D_k$ and the leading harmonics specify the
spin texture.}
\label{fig:workflow}
\end{figure*}

\section{Symmetry classification at surfaces and under electric fields}
\label{sec:symmetry}

A perpendicular electric field selects one of the two normals to $(hkl)$.
Cleaving the crystal along $(hkl)$ also fixes the position of the boundary
and the side occupied by the solid. Figure~\ref{fig:workflow} shows how
these two conditions select operations from the zero-field bulk SSG $G_0$.
We consider a single magnetic domain with fixed ordered moments and neglect
spin-orbit coupling.

\subsection{Surface and normal-field spin space groups}
\label{sec:subgroups}

An element $g=\{U\Vert R\mid\boldsymbol{\tau}\}$ of $G_0$ maps a fractional
coordinate $\mathbf x$ to $R\mathbf x+\boldsymbol{\tau}$ and transforms a
Cartesian spin vector by $U\in O(3)$~\cite{Jiang2024PRX,Liu2022SpinGroup}.
With time reversal included in $U$, $\eta_g=\det U$ is $+1$ for a unitary
operation and $-1$ for an antiunitary one.

Let $\mathbf h=(h,k,l)^{\mathsf T}$ be the Miller covector in the lattice
coordinates used for $R$ and $\boldsymbol{\tau}$. The Cartesian unit normal
$\hat{\mathbf n}$ points along $h\mathbf a^*+k\mathbf b^*+l\mathbf c^*$,
where $\mathbf a^*,\mathbf b^*,\mathbf c^*$ are the reciprocal basis
vectors of the chosen lattice. A static electric field $\mathbf E=E\hat{\mathbf n}$ is a time-even polar
vector. Its stabilizer in $G_0$ is therefore
\begin{equation}
 \Gfield=\{g\in G_0\mid R^{\mathsf T}\mathbf h=\mathbf h\}.
 \label{eq:field}
\end{equation}
Every pure translation of the magnetic lattice belongs to $\Gfield$. We use
$\mathbf E$ to specify the symmetry of a uniform polar perturbation of the
periodic crystal. A periodic polar distortion along $\hat{\mathbf n}$ has
the same subgroup if it preserves the operations in Eq.~(\ref{eq:field}).
The microscopic electric potential and its screening in a metal lie outside
this symmetry analysis.

Take the terminating plane to be $\mathbf h^{\mathsf T}\mathbf x=d$, with
the solid filling the half-space $\mathbf h^{\mathsf T}\mathbf x\le d$.
Every element of $\Gfield$ shifts $\mathbf h^{\mathsf T}\mathbf x$ by
$\mathbf h^{\mathsf T}\boldsymbol{\tau}$ and preserves the half-space if and
only if that shift vanishes. An ideal, unreconstructed surface~\cite{Belashchenko2026Roughness} therefore has
SSG
\begin{equation}
 \Gsurf=\{g\in\Gfield\mid
           \mathbf h^{\mathsf T}\boldsymbol{\tau}=0\}.
 \label{eq:surface}
\end{equation}
Bulk operations are tabulated modulo the magnetic translation lattice
$\mathcal T_{\rm mag}$. For an operation in $\Gfield$, its listed
representative can displace the boundary. Its coset contributes to
$\Gsurf$ if there exists a pure magnetic
translation $\mathbf T\in\mathcal T_{\rm mag}$ for which $\mathbf h^{\mathsf
T}(\boldsymbol{\tau}+\mathbf T)=0$. Only representatives with zero normal
displacement belong to the surface group. Thus
$\Gsurf\subseteq\Gfield\subseteq G_0$, with all in-plane magnetic lattice
translations retained. An interlayer translation paired
with a spin rotation can survive the field and be lost at the boundary.
Pure spin operations survive both reductions because they leave every
atomic position fixed.

Applying a uniform field normal to this surface selects the intersection
$\Gsurf\cap\Gfield=\Gsurf$. The field can change the amplitude of
a surface response while preserving its selection rules, provided the
termination and magnetic order retain their symmetry.

\subsection{Compensation, spin dimension, and wave character}
\label{sec:textures}

A uniform spin magnetization must be invariant under every spin operation
in $G$. The allowed magnetization vectors form the subspace
\begin{equation}
 \mathcal M(G)=\bigcap_{g\in G}\ker(U_g-I).
 \label{eq:moment}
\end{equation}
We evaluate Eq.~(\ref{eq:moment}) separately for $G_0$, $\Gfield$, and
$\Gsurf$. A subgroup can allow a uniform moment even when the parent forbids
one~\cite{Weber2024SurfaceMagnetization}. We assign a symmetry-compensated class when $\mathcal M(G)=\{0\}$.

Let $\mathbf s(\mathbf k)$ denote the spin expectation value of an isolated
band or the spin spectral weight summed over a degenerate multiplet. At a
surface the spectral weight can also be projected onto a layer preserved by
$\Gsurf$. For symmetry-related states,
\begin{equation}
 \mathbf s(K_g\mathbf k)=U_g\mathbf s(\mathbf k),\qquad
 K_g=\eta_g R_g^{-\mathsf T},
 \label{eq:spin-cov}
\end{equation}
where $K_g$ acts on fractional reciprocal coordinates. At a surface we use
its induced action on the two in-plane coordinates. At generic $\mathbf k$,
the little group $G_{\mathbf k}$ consists of the operations that fix
$\mathbf k$ modulo a reciprocal lattice vector of the relevant bulk or
surface lattice. The spin vectors invariant under all these operations form
the subspace
\begin{equation}
 \mathcal V_{\mathbf k}(G)=
   \bigcap_{g\in G_{\mathbf k}}\ker(U_g-I),\qquad
 D_k=\dim\mathcal V_{\mathbf k}(G).
 \label{eq:spin-dim}
\end{equation}
If $D_k=0$, symmetry forbids spin polarization. In a noncollinear magnet,
this can hold even for a nondegenerate band~\cite{Song2026PRX}. When
$D_k=1$, any allowed polarization lies along a single axis, whereas $D_k=2$
and $D_k=3$ permit coplanar and noncoplanar spin textures,
respectively~\cite{Song2026PRX,Luo2026Newton}.

We evaluate $D_k$ over the three-dimensional Brillouin zone of the
zero-field parent. For $\mathbf E\perp(hkl)$ we apply
Eqs.~(\ref{eq:spin-cov}) and (\ref{eq:spin-dim}) on the transverse plane
$k_\perp=\mathbf k_{\rm cart}\cdot\hat{\mathbf n}=0$ through $\Gamma$. This
plane and the surface Brillouin zone share the in-plane momentum coordinates
$\mathbf k_\parallel$. We retain all three spin components in each geometry.

For compensated textures with $D_k>0$, we ask whether any operation
reverses all momenta in the space under consideration. If
$K_g=-I$, the even and odd parts of $\mathbf s(\mathbf k)$ lie in the
orthogonal $+1$ and $-1$ eigenspaces of $U_g$, respectively. A texture
with both parities is then hybrid, as in $(p,d)$. If no such operation
exists, generic $\mathbf k$ and $-\mathbf k$ belong to distinct orbits.
Both parities are then allowed in every spin channel, giving mixed
waves such as $p+d$. For a surface or a field plane, this test uses the
two-dimensional action of $K_g$.

Near $\Gamma$, we assign wave characters from the even and odd parts of the
texture under $\mathbf k\mapsto-\mathbf k$. For each spin channel and parity
we assign the lowest degree with a nonzero symmetry-allowed projection. Degrees $1,2,3,4$ give
$p$, $d$, $f$, and $g$ waves, with higher degrees following the same scheme.
The coefficients depend on the material. Two independent components can
also have the same wave character, as in $(d,d)$.

We retain the real-space
magnetic order alongside the wave label. For example, a single even-wave
channel identifies altermagnetism in a compensated collinear magnet.
Coplanar order can produce the same momentum-space
pattern~\cite{Song2026PRX}. For noncollinear NiS$_2$, a Landau analysis
has identified even spin multipoles in the proposed achiral altermagnetic
phases~\cite{Hu2026NiS2}.

For a fixed $(hkl)$, each harmonic allowed on the field plane also
satisfies the surface constraints, since $\Gsurf\subseteq\Gfield$ and the
two groups act on the same in-plane momentum coordinates near $\Gamma$.
Cleaving the crystal can admit a lower-order harmonic or an additional spin
component. The same inclusion holds for uniform moments,
$\mathcal M(\Gfield)\subseteq\mathcal M(\Gsurf)$. For the same orientation,
symmetry can enforce compensation on the field plane yet allow a net moment
at the surface. Section~\ref{sec:survey} illustrates both effects.

Consider the (100) face of coplanar La$_2$Co$_3$. In the bulk, the spin
rotation $C_{2y}$ paired with the translation $(\mathbf a+\mathbf b)/2$
(written in magnetic lattice coordinates) leaves every crystal momentum
fixed while mapping $(s_x,s_y,s_z)$ to $(-s_x,s_y,-s_z)$. An electric field
normal to (100) preserves this operation, so only $s_y$ is allowed on the
transverse plane. At the (100) boundary the translation shifts the
fractional $a$ coordinate by one half. No pure magnetic lattice translation
cancels this shift, so the operation is lost. The remaining surface
symmetries force $s_y$ to be even in $k_b$ and odd in $k_c$, and $s_z$ to be
odd in both $k_b$ and $k_c$, leaving $s_y\propto k_c$ and $s_z\propto k_b
k_c$ as the leading allowed harmonics. On the line $k_b=0$, $s_z$ vanishes
by symmetry. At generic surface momenta both components of the hybrid
$(p,d)$ texture are allowed.

\subsection{Bulk, surface, and field-induced transport}
\label{sec:transport}

The generalized Jahn symbol of a response tensor specifies how its
indices transform under the spin point operations of an
SSG~\cite{Etxebarria2025,Elcoro2026STENSOR}. Each $M$ denotes a spin
index and each $V$ a polar spatial index. The prefix $a$ supplies the
factor $\eta_g=\det U$. Requiring invariance under $G_0$, $\Gsurf$,
and $\Gfield$ gives the allowed tensor components in the zero-field bulk,
at the $(hkl)$ surface, and under $\mathbf E\perp(hkl)$,
respectively~\cite{Watanabe2024Disentangling}.
For a component forbidden by $G_0$ in uniform transport, we call the
response \emph{surface-induced} if $\Gsurf$ allows
it~\cite{Hu2026Surface} and \emph{field-induced} if $\Gfield$ allows
it~\cite{Sheoran2026Tuning}.

Consider the Edelstein tensor $\chi$ and the spin conductivity $\sigma$.
Each operation of $\Gsurf$ preserves the depth of every atomic plane,
so we can apply the selection rules to each layer $\ell$
separately~\cite{Zhou2026LayerEE,Wang2025LayerSH}. We distinguish the
weak in-plane probe field $\mathbf e$ from the normal field $\mathbf E$
used to define $\Gfield$. The probe induces a spin density and a spin
current,
\begin{equation}
 \delta s^a_\ell=\sum_j\chi^a_{\ell j}e_j,\qquad
 J^a_{\ell i}=\sum_j\sigma^a_{\ell ij}e_j .
 \label{eq:responses}
\end{equation}
Here $a$ labels the spin polarization and $i,j$ the in-plane current
and probe directions. We decompose each tensor into parts even $(+)$
and odd $(-)$ under time reversal $\mathcal T$. Upon reversal of all
ordered moments, the even part is unchanged and the odd part changes
sign~\cite{Gonzalez2024Edelstein,Zelezny2017SpinCurrent}. Since $M$
is odd under $\mathcal T$, the extra sign from the prefix $a$ makes
a tensor with one spin index $\mathcal T$-even. For each parity,
interchanging $i$ and $j$ further separates the spin
conductivity into symmetric $(ij)$ and antisymmetric $[ij]$ parts.
The two Edelstein and four spin conductivity contributions in
Table~\ref{tab:transport} can each be tested for invariance under
$G_0$, $\Gsurf$, and $\Gfield$.

\begin{table}[t]
\caption{Generalized Jahn symbols of the Edelstein and spin conductivity
tensors. The layer index is omitted. In the Jahn symbols, $[V^2]$
and $\{V^2\}$ denote symmetric and antisymmetric spatial indices,
respectively. We use the term Hall for the antisymmetric
parts~\cite{Mook2020MagneticSpinHall}. The longitudinal example
($i=j$) involves spin-orbit coupling.}
\label{tab:transport}
\setlength{\tabcolsep}{2pt}
\renewcommand{\arraystretch}{1.52}
\begin{tabular*}{\columnwidth}{@{\extracolsep{\fill}}lcl@{}}
\toprule
Component & Jahn symbol & Representative effect \\
\midrule
$\chi^{a,(+)}_j$ & $aMV$ & Conventional Edelstein~\cite{Gonzalez2024Edelstein,Chakraborty2025Edelstein} \\
$\chi^{a,(-)}_j$ & $MV$ & Magnetic Edelstein~\cite{Gonzalez2024Edelstein} \\
\midrule
$\sigma^{a,(+)}_{(ij)}$ & $aM[V^2]$ & Longitudinal spin current~\cite{Wimmer2015Longitudinal} \\
$\sigma^{a,(+)}_{[ij]}$ & $aM\{V^2\}$ & Spin Hall~\cite{Hu2025ChiralHall} \\
$\sigma^{a,(-)}_{(ij)}$ & $M[V^2]$ & Spin splitter~\cite{GonzalezHernandez2021SpinSplitter} \\
$\sigma^{a,(-)}_{[ij]}$ & $M\{V^2\}$ & Magnetic spin Hall~\cite{Mook2020MagneticSpinHall} \\
\bottomrule
\end{tabular*}
\end{table}

\begin{table*}[t]
\caption{Symmetry-allowed spin textures by bulk class in MAGNDATA for
$H=\max(|h|,|k|,|l|)\leq 2$. $N_{\mathrm{str}}$ counts the magnetic
structures in each row. We obtain $N_{\mathrm{ori}}$ by summing the
number of symmetry-inequivalent orientations over these structures. For
each geometry, the parity counts and their total include only
orientations for which symmetry enforces spin compensation and permits a
nonzero spin texture ($D_k>0$). The indented rows subdivide the bulk
$D_k>0$ class.}
\label{tab:survey-parity}
\centering
\small
\setlength{\tabcolsep}{3pt}
\renewcommand{\arraystretch}{1.14}
\begin{tabular*}{\textwidth}{@{\extracolsep{\fill}}lrrrrrrrrrrrr@{}}
\toprule
 & & & \multicolumn{5}{c}{Field plane, $\mathbf E\perp(hkl)$} & \multicolumn{5}{c}{Ideal surface $(hkl)$}\\
\cmidrule(lr){4-8}\cmidrule(l){9-13}
Bulk class & $N_{\mathrm{str}}$ & $N_{\mathrm{ori}}$ &
Even & Odd & Hybrid & Mixed & Total &
Even & Odd & Hybrid & Mixed & Total\\
\midrule
$D_k=0$ & 850 & 17,705
    & 831 & 2,904 & 79 & 0 & 3,814
    & 863 & 2,411 & 70 & 0 & 3,344\\
\addlinespace[2pt]
$D_k>0$ & 363 & 6,544
    & 921 & 1,917 & 308 & 53 & 3,199
    & 554 & 1,609 & 156 & 32 & 2,351\\
\quad Even & 216 & 3,815
    & 911 & 0 & 225 & 24 & 1,160
    & 543 & 0 & 97 & 18 & 658\\
\quad Odd & 93 & 1,959
    & 0 & 1,913 & 0 & 0 & 1,913
    & 4 & 1,608 & 12 & 2 & 1,626\\
\quad Hybrid & 31 & 465
    & 9 & 0 & 75 & 0 & 84
    & 6 & 0 & 47 & 0 & 53\\
\quad Mixed & 23 & 305
    & 1 & 4 & 8 & 29 & 42
    & 1 & 1 & 0 & 12 & 14\\
\midrule
Total & 1,213 & 24,249
    & 1,752 & 4,821 & 387 & 53 & 7,013
    & 1,417 & 4,020 & 226 & 32 & 5,695\\
\bottomrule
\end{tabular*}
\end{table*}

Two of these six contributions obey the selection rules for the $p$-
and $d$-wave terms in Sec.~\ref{sec:textures}. By
Eq.~(\ref{eq:spin-cov}), each momentum component transforms as a polar
vector component with an additional factor $\eta_g$. The coefficient
of $k_j$ in $s^a(\mathbf k)$ thus has the Jahn symbol $aMV$ of the
$\mathcal T$-even Edelstein tensor $\chi^{a,(+)}_j$. In $k_i k_j$ the
two factors of $\eta_g$ cancel, and interchanging $i$ and $j$ leaves
the product unchanged. The quadratic coefficient has the
same Jahn symbol $M[V^2]$ as the symmetric part of the $\mathcal T$-odd
spin conductivity~\cite{Zelezny2017SpinCurrent,Hayami2019SpinSplitting,GonzalezHernandez2021SpinSplitter},
\begin{equation}
 \sigma^{a,(-)}_{\ell(ij)}
 =\tfrac12\bigl(\sigma^{a,(-)}_{\ell ij}+\sigma^{a,(-)}_{\ell ji}\bigr).
 \label{eq:d-wave-response}
\end{equation}
The traceless part in $i,j$ transforms as a $d$ wave. The trace
transforms as a uniform spin and vanishes whenever symmetry enforces
compensation [Eq.~(\ref{eq:moment})]. If a $p$- or $d$-wave
term forbidden in the bulk becomes allowed at a surface or on the
transverse field plane, the corresponding layer or field-induced
transport coefficient is also allowed. Symmetry alone does not fix
its magnitude.

In a film of $N$ planes, a symmetry exchanging the two faces pairs
layer $\ell$ with $\bar\ell=N+1-\ell$. Let $T_\ell$ denote a component
of the Edelstein or spin-conductivity tensor on layer $\ell$. If the
operation that exchanges the two faces does not mix this component
with others in a common laboratory frame, then
\begin{equation}
 T_{\bar\ell}=\lambda T_\ell,\qquad \lambda=\pm1 .
 \label{eq:layer-cov}
\end{equation}
Applying the exchange operation to the indices in the Jahn symbol fixes
$\lambda$. For $\lambda=+1$ the paired contributions add in the film
sum~\cite{Sorn2026SurfaceSplitter}. For $\lambda=-1$ they cancel, and the component vanishes on the
central plane for odd $N$. If no symmetry exchanges the faces, their
responses can differ in both sign and magnitude.
Section~\ref{sec:la2co3} applies these relations to a hybrid $(p,d)$
surface texture.

\section{Surface and field-induced magnetic classes in MAGNDATA}
\label{sec:survey}

We applied the classification of Sec.~\ref{sec:symmetry} to 1,626
experimental magnetic structures in MAGNDATA~\cite{Gallego2016}. After
removing 99 entries with partial site occupancy, we determined the bulk SSG~\cite{Jiang2024PRX,Zhang2026IRSSG,Song2025Irreps}
of the remaining 1,527 structures from their atomic positions and
ordered magnetic moments using tolerances of $10^{-3}$~\AA\ and
$10^{-3}\,\mu_{\rm B}$, respectively. We retained the 1,213 structures whose
bulk SSG enforces zero net spin magnetization. Distinct magnetic orders of
the same compound count as separate MAGNDATA entries.

For each parent we considered every face with primitive Miller indices
satisfying $H=\max(|h|,|k|,|l|)\leq 2$ in the standard conventional cell of
the chemical structure. Pairing $(hkl)$ with $(\bar h\bar k\bar l)$ gives 49
candidate orientations per structure. Reversing the normal leaves the
subgroup tests unchanged, although opposite terminations can have different
spectra and field reversal can change the coefficient of an allowed harmonic.
Within each structure, we count orientations related by the spatial
symmetries of the chosen magnetic domain only once. The 59,437
structure--orientation pairs thus yield $N_{\mathrm{ori}}=24,249$
symmetry-inequivalent orientations. The symmetry tests in
Sec.~\ref{sec:textures} determine the allowed parities for each orientation,
and Table~\ref{tab:survey-parity} organizes the resulting field-plane
and surface counts by bulk class. Some zeros are enforced by symmetry.
The others correspond to allowed combinations for which we found no
example in the survey. We prove the selection rules for the
symmetry-enforced zeros in Sec.~\SMsec{S5} of the Supplemental Material~\cite{SupplementalMaterial},
where we also describe the spin basis and counting procedure.

We searched both parity sectors through degree nine. Table~\SMtable{}%
\nocite{Kresse1996PlaneWave,Blochl1994PAW,Kresse1999PAW,Perdew1996PBE,Ma2015Constraint,Pizzi2020Wannier,Wu2018WannierTools,LopezSancho1985,Bastin1971,Bonbien2020} lists the zero-field bulk class,
the class in the $(hkl)$ surface Brillouin zone, and the class on the
transverse plane $k_\perp=0$ through $\Gamma$ for $\mathbf E\perp(hkl)$.

\subsection{Emergence of spin textures in bulk antiferromagnets with \texorpdfstring{$D_k=0$}{D\_k = 0}}
\label{sec:survey-emergence}

As summarized in Table~\ref{tab:survey-parity}, symmetry enforces
$D_k=0$ at generic bulk momenta in 850 of the 1,213 parent structures.
These parents account for 17,705 inequivalent orientations. Symmetry
permits a compensated texture at the surface for
3,344 orientations across 450 structures and on the transverse field
plane for 3,814 orientations across 296 structures.
Among conventional collinear parents with $D_k=0$, symmetry allows
surface altermagnetism of $d$-wave character for 817 orientations,
$g$-wave character for four, and $i$-wave character for two. These
collinear parents admit a compensated texture on the transverse field
plane for 781 orientations. In each case the texture has $d$-wave
character.

For coplanar parents with bulk $D_k=0$, spin components in the plane
of the ordered moments are even under momentum reversal, whereas the
component normal to that plane is odd. The crystal orientation and
the symmetries retained at the surface or under a normal field
determine which components are allowed. In FeGe$_2$ (entry 2.68),
the (001) surface permits two $g$-wave spin
components, whereas the corresponding $k_\perp=0$ field plane permits only
one. On (110), both geometries allow a single $d$-wave component. In
La$_2$Co$_3$ (entry 1.745), both geometries permit a single $p$-wave channel
on (001). On (100) the field plane permits a $p$ wave, and the surface
admits the additional $d$-wave component of the hybrid $(p,d)$ texture
derived in Sec.~\ref{sec:textures}. Section~\SMsec{S2} of the Supplemental
Material~\cite{SupplementalMaterial} derives the allowed harmonics for
both compounds from the surviving SSG generators. For coplanar
parents with bulk $D_k=0$, two orientations admit the hybrid $(d,d,f)$
texture at the surface (Table~\SMtable{}). The two $d$-wave components
lie in the plane of the ordered moments and the $f$-wave component is
normal to it, allowing a noncoplanar surface spin texture.

Across all parents, the inclusion $\Gsurf\subseteq\Gfield$ relates the two surveys.
Of the 7,013 orientations that admit a compensated texture on the field
plane, 5,191 also admit one at the surface. For the other 1,822, the
surface subgroup permits a uniform spin moment. Removing an operation
that shifts the boundary can also allow a surface texture when the
corresponding field plane has $D_k=0$. This occurs for 504 orientations
across 265 structures. Of these orientations, 417 belong to parents
with $D_k=0$ in the zero-field bulk.

\begin{figure*}[t]
\centering
\includegraphics[width=0.91\textwidth]{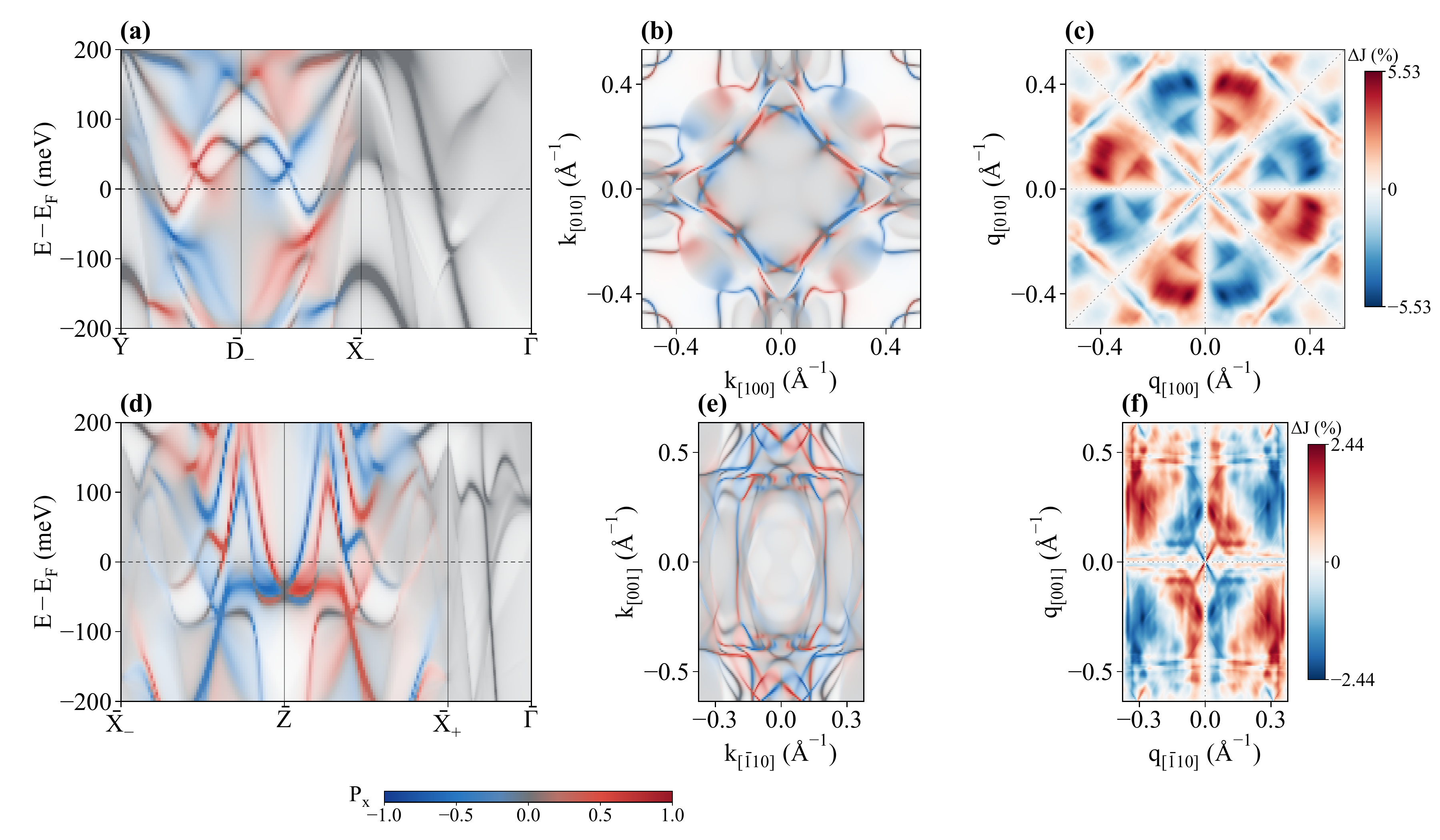}
\caption{Surface spin polarization and predicted quasiparticle interference (QPI) for
Ge-terminated FeGe$_2$ (MAGNDATA entry 2.68) at zero normal bias. The rows show the
semi-infinite (001) and (110) surfaces, respectively. (a,d)
Surface spectral functions along the indicated paths, with color giving
the $[100]$ polarization $P_x=\mathrm{Tr}(\rho_s\sigma_x)/\mathrm{Tr}(\rho_s)$
and opacity encoding spectral weight on the outermost magnetic repeat.
Here $\rho_s$ is its spectral density matrix and $\sigma_x$ is the Pauli matrix.
(b,e) Fermi-level maps of $P_x$ versus in-plane momentum $\mathbf k$.
(c,f) Spin-projected joint-density-of-states (JDOS) estimate of the QPI contrast,
plotted as $100[J_+(\mathbf q)-J_-(\mathbf q)]/J_+(0)$ in percent
versus scattering vector $\mathbf q$, where $J_\pm$ are autocorrelations
of positive and negative $[100]$ spin-projected spectra after vacuum
filtering (3~eV barrier, 7~\AA\ tip height). Dotted lines mark $g$-wave
nodes on (001) and $d$-wave nodes on (110). Color scales in (c) and (f)
span $\pm 5.53\%$ and $\pm 2.44\%$. Spectra use the SSG-symmetrized
Wannier Hamiltonian and a 5~meV half-width.}
\label{fig:fege2-surfaces}
\end{figure*}

\subsection{Changes of wave character in textured parents}
\label{sec:survey-wave}

We next consider the 363 parent structures with bulk $D_k>0$, which
account for 6,544 symmetry-inequivalent orientations
(Table~\ref{tab:survey-parity}). The allowed surface and field-plane
textures can differ from their bulk counterparts in spin dimensionality,
momentum parity, and leading harmonics.

For some even-wave parents, additional odd harmonics give rise to hybrid
or mixed textures. Among the 3,815 inequivalent orientations of these
parents, the transverse field plane permits hybrid textures for 225
orientations and mixed textures for 24. The corresponding surface counts
are 97 and 18, respectively.

For odd-wave parents, 1,913 of the 1,959 transverse field planes retain
purely odd textures, while symmetry forbids spin polarization at generic
momenta on the remaining 46 planes. At the surface, all four parity
classes occur. Of particular interest are the four orientations that
permit purely even surface textures. In all four cases, the bulk permits
a single $f$-wave spin component, whereas the (110) surface permits two
$d$-wave components and the corresponding transverse field plane has
$D_k=0$.

Only two of the 363 parents have a single-channel $p+d$ texture in the
bulk. Among the even-wave parents, all mixed textures we find come from
three bulk $d$-wave structures. In each case, the additional $p$ wave
lies along the same spin axis as the $d$ wave.

Two examples illustrate how an additional spin direction can enter.
Coplanar NdFeO$_3$ (entry 0.337) admits two bulk $d$-wave components.
For $\mathbf E\perp(010)$, the transverse plane allows $(p,d)$.
At the (010) surface the $p$ wave remains normal to the spin plane,
while two independent $d$-wave directions are allowed within it.
The surface label is therefore $(p,d,d)$. A tilted spin axis can
project both parities onto one component without changing this label.

In noncoplanar HoMnO$_3$ (entry 0.42), the transverse plane for
$\mathbf E\perp(001)$ permits two mixed $p+d$ channels, giving
$(p+d,p+d)$. The (001) surface allows a third channel, $f+i$,
giving $(p+d,p+d,f+i)$.

\section{Surface spectra and layer-resolved transport}
\label{sec:materials}

\begin{figure*}[t]
\centering
\includegraphics[width=0.90\textwidth]{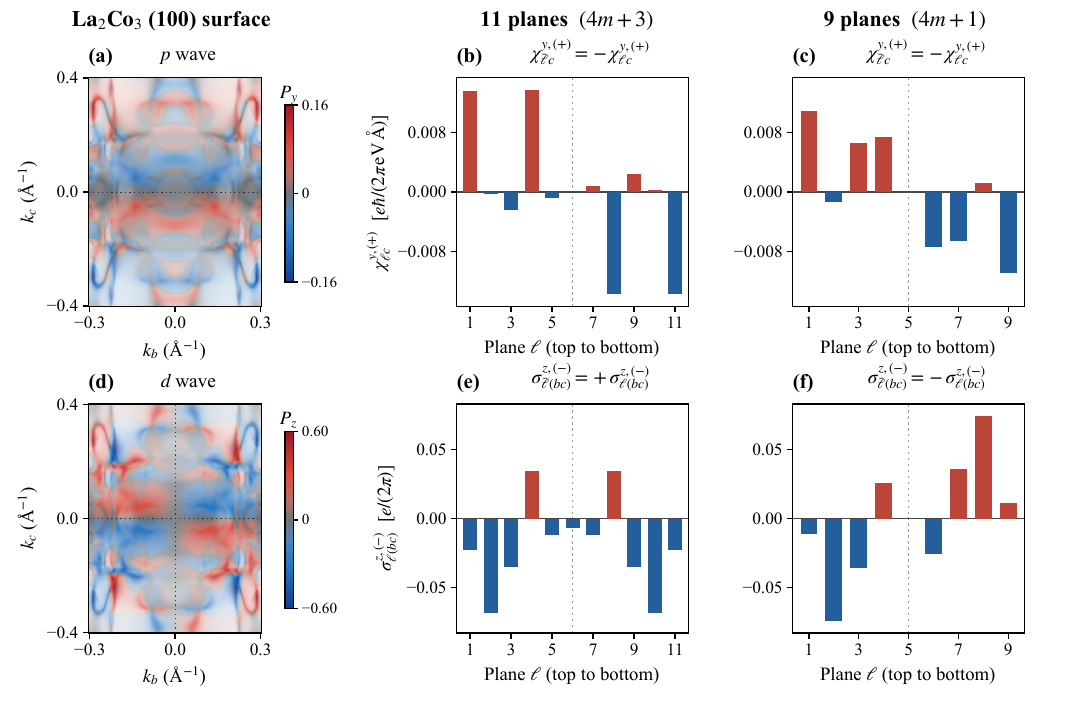}
\caption{Surface spin texture and layer-resolved dc transport in
Co-terminated La$_2$Co$_3$(100) (MAGNDATA entry 1.745) at zero normal
bias. (a,d) Fermi-level maps of $P_y$ ($y\parallel b$) and $P_z$
($z\parallel c$) on the same semi-infinite surface. Color gives the spin
polarization on independent scales and opacity gives the spectral weight
of the outermost magnetic repeat. Dotted lines mark symmetry-enforced
nodes through $\bar\Gamma$. (b,c) The $\mathcal T$-even layer Edelstein
coefficient $\chi^{y,(+)}_{\ell c}$ associated with the $p$ wave in (a).
(e,f) The $\mathcal T$-odd layer spin conductivity
$\sigma^{z,(-)}_{\ell(bc)}$ associated with the $d$ wave in (d), averaged
over the two current and probe geometries $bc$ and $cb$
[Eq.~(\ref{eq:d-wave-response})]. The middle and right columns show
films of $N=11$ and 9 atomic planes, respectively. We number the planes
from the top Co termination. The equations relate planes $\ell$ and
$\bar\ell=N+1-\ell$ on opposite sides of the central plane (vertical
dotted line). The spectral half-width is 5~meV.
Transport uses a $64\times64$ in-plane mesh and a 100~meV half-width.}
\label{fig:la2co3-transport}
\end{figure*}

We compare the spin texture on two Ge-terminated faces of FeGe$_2$ and
then examine how two spin channels on the same Co-terminated face of
La$_2$Co$_3$ contribute to layer transport. We set the normal bias to zero
and neglect spin-orbit coupling throughout. Section~\SMsec{S1} of the
Supplemental Material~\cite{SupplementalMaterial} describes how we
constructed the Wannier Hamiltonians and calculated the surface spectra
and layer responses.

\subsection{Facet-dependent spin polarization in \texorpdfstring{FeGe$_2$}{FeGe2}}
\label{sec:fege2}

We consider the compensated coplanar structure of tetragonal FeGe$_2$
proposed from neutron diffraction and tabulated as MAGNDATA entry
2.68~\cite{Forsyth1964FeGe2,Gallego2016}. A subsequent neutron study
reported a collinear low-temperature phase~\cite{Corliss1985FeGe2}.
Our predictions refer to the coplanar configuration. In its bulk SSG,
inversion combined with time reversal protects a doublet with zero net
spin polarization at every momentum. A single surface removes this
protection at generic momenta. Starting from constrained noncollinear
density-functional calculations, we constructed a 104-component spinor
Wannier Hamiltonian, symmetrized it under the bulk SSG, and obtained the
surface Green's functions for ideal Ge-terminated (001) and (110) faces.
We denote the spin polarization of the outermost magnetic repeat along
axis $i$ by $P_i$.

On (001), both $P_x$ and $P_y$ change sign across the in-plane axes and
diagonals. Their lowest allowed form near $\bar\Gamma$ is
$k_x k_y(k_x^2-k_y^2)$, giving two $g$-wave spin channels. On (110), only
$P_x$ survives in the chosen spin frame. Its leading harmonic is $k_1k_2$,
where the surface coordinates run along $[\bar{1}10]$ and $[001]$.
Figure~\ref{fig:fege2-surfaces} shows the same $[100]$ spin projection on
both facets. Along the first two segments of each path, mirror-related
points on a spectral ridge carry opposite $P_x$ [panels (a,d)]. The
final segment to $\bar\Gamma$ retains an antiunitary symmetry that
protects double degeneracy.

The Fermi-level maps show the change of sign across the nodal directions
[Fig.~\ref{fig:fege2-surfaces}(b,e)]. On representative circles about
$\bar\Gamma$, $P_x$ alternates in eight sectors on (001) and four on
(110), at radii of 0.133 and 0.045~\AA$^{-1}$, respectively. On (001), $P_y$ has
the same symmetry-enforced nodes as $P_x$. Figure~\SMfig{fig:fe-maps}{S1}
of the Supplemental Material~\cite{SupplementalMaterial} compares all
three spin projections on both facets. The axial and
diagonal nodal lines on (001) also appear in the calculated
spin-dependent quasiparticle interference (QPI) contrast, while the (110) contrast changes sign across
the two axial lines [Fig.~\ref{fig:fege2-surfaces}(c,f)]. With the same
vacuum-tunneling filter on both faces, the peak absolute contrasts in the
spin-projected joint density of states (JDOS)
are 5.53\% and 2.44\%, respectively. Spin-selective tunneling~\cite{Yang2026SpinTunneling,Gu2026RealSpace} could test these predicted nodes. Converting the contrast to a tunneling
conductance would require the tip and impurity matrix elements~\cite{Hu2025QPI}.

\subsection{Hybrid surface texture and layer transport in \texorpdfstring{La$_2$Co$_3$}{La2Co3}}
\label{sec:la2co3}

For coplanar La$_2$Co$_3$ (MAGNDATA entry
1.745~\cite{Gignoux1985LaCo,Gallego2016}), the (100) boundary removes the
spin rotation paired with the half translation identified in
Sec.~\ref{sec:textures}. For a field normal to (100), symmetry permits only a $p$-wave
channel on the transverse momentum plane. The surface also permits a $d$-wave component. The two
projections of the same Co-terminated surface spectrum resolve both
channels at the Fermi level [Fig.~\ref{fig:la2co3-transport}(a,d)].
$P_y$ is odd in $k_c$ and even in $k_b$, whereas $P_z$ changes sign under
either $k_b\to-k_b$ or $k_c\to-k_c$. Together they form a hybrid $(p,d)$
texture.

We used the SSG-symmetrized 200-component bulk Wannier Hamiltonian and
a symmetrized La/Co $d$-orbital spin probe to calculate transport in
ideal films with two Co terminations. A uniform in-plane field drives the
whole film. We evaluated the dc Kubo--Bastin response of the coupled
film with the spin density or spin current projected onto each atomic
plane.

Of the four independent in-plane response coefficients, the two in
Fig.~\ref{fig:la2co3-transport} transform like the observed surface
harmonics. For the layer profiles of all four, see
Fig.~\SMfig{fig:la-all}{S2} in the Supplemental Material~\cite{SupplementalMaterial}.
The $p$-wave term
$s_y\propto k_c$ corresponds to $\chi^{y,(+)}_{\ell c}$ [panels (b,c)].
For this component symmetry forbids the $\mathcal T$-odd part, so
$\delta s_\ell^y=\chi^{y,(+)}_{\ell c}e_c$ for a probe along $c$.
The same probe drives a spin current $J^z_{\ell b}=\sigma^z_{\ell bc}e_c$.
Here symmetry forbids the $\mathcal T$-even spin conductivity but allows
both symmetric and antisymmetric $\mathcal T$-odd parts. Only the
symmetric part $\sigma^{z,(-)}_{\ell(bc)}$ transforms like the $d$-wave
term $s_z\propto k_bk_c$. We obtain it by averaging the $bc$ and $cb$
responses [Eq.~(\ref{eq:d-wave-response}) and panels (e,f)].

The two films have identical Co terminations but differ in magnetic
stacking. In the 11-plane film, inversion exchanges the two faces and
preserves spin. The single polar index of $\chi^{y,(+)}_{\ell c}$
changes sign, whereas the two polar indices of
$\sigma^{z,(-)}_{\ell(bc)}$ give a positive sign in
Eq.~(\ref{eq:layer-cov}). The $\mathcal T$-even Edelstein contributions
cancel in the film sum, while the paired symmetric spin
conductivities add. The symmetric component peaks in magnitude on the
second plane from each face. On plane $\ell=2$, the $bc$ and $cb$
components are $-0.0891$ and $-0.0483$ in units of $e/(2\pi)$.
Their average gives $\sigma^{z,(-)}_{2(bc)}=-0.0687\,e/(2\pi)$
[Fig.~\ref{fig:la2co3-transport}(e)], compared with $-0.0227\,e/(2\pi)$
on the outermost Co plane.

In the 9-plane film the operation exchanging the faces combines
inversion and a translation with the spin rotation $C_{2y}$. This
rotation preserves $s_y$ and reverses $s_z$. Both coefficients plotted
in Fig.~\ref{fig:la2co3-transport} therefore change sign between paired
planes, vanish on the central plane, and cancel in the film sum.
This cancellation depends on the component. For example, $C_{2y}$
reverses $s_x$, so the $\mathcal T$-odd Edelstein coefficient
$\chi^{x,(-)}_{\ell b}$ has the same sign on paired planes of the
9-plane film. Both films have the same surface $(p,d)$ classification, but their
magnetic stacking determines whether the $d$-wave contributions add
or cancel across the film.

\begin{acknowledgments}
This work was supported by the Science Center of the National Natural
Science Foundation of China (Grant No.~12188101), the National Key
R\&D Program of China (Grant No.~2022YFA1403800), and the National
Natural Science Foundation of China (Grant Nos.~12274436, 12621008,
and 12604254). H.W.\ acknowledges support from the New Cornerstone
Science Foundation through the XPLORER PRIZE.
\end{acknowledgments}

\section*{Data availability}
The data and code for the high-throughput survey are publicly available
on MatElab at\newline
{\urlstyle{same}\url{https://matelab.iphy.ac.cn/eln/link.html#/226/surf}}.\newline
The archive also includes the input
files for the first-principles calculations, surface spectra, and
layer-resolved transport data.

\bibliography{references}

\ifdefined\PRXonly\else
  \ifdefined\SMstandalone
  \maketitle
\else
  \clearpage
\fi
\onecolumngrid
\SMstart
\setcounter{figure}{0}
\renewcommand{\thefigure}{S\arabic{figure}}
\renewcommand{\theHfigure}{S\arabic{figure}}
\ifdefined\SMstandalone\else\pdfbookmark[0]{Supplemental Material}{sm}%
\phantomsection\label{sm:contents}\fi
\begin{center}
\ifdefined\SMstandalone\else
{\Large\bfseries Supplemental Material\par}
\medskip
\fi
{\large\bfseries Contents\par}
\end{center}

\newcommand{\SMline}[3]{%
  \par\ifnum#1=1\relax\addvspace{15pt}\fi
  \noindent\ifnum#1=1\bfseries\else\mdseries\fi\ifnum#1=2\relax\hspace*{1.6em}\fi
  \hyperref[sm:#2]{\makebox[3.6em][l]{#2}#3}\dotfill\pageref{sm:#2}\par}
\newcommand{\SMheading}[3]{%
  \par\addvspace{12pt}
  \pdfbookmark[#1]{#2  #3}{sm-#2}\phantomsection\label{sm:#2}%
  \noindent{\ifnum#1=1\large\bfseries\else\bfseries\fi #2\quad #3\par}
  \nobreak\smallskip}
\newcommand{\SMsection}[2]{\SMitem{1}{#1}{#2}}
\newcommand{\SMsubsection}[2]{\SMitem{2}{#1}{#2}}
\begingroup\hypersetup{linkcolor=black}\fontsize{11}{17}\selectfont
\let\SMitem\SMline
\SMsection{S1}{Computational methods}
\SMsubsection{S1.A}{First-principles calculations}
\ifx\SMitem\SMheading
The crystal structures and coplanar magnetic orders of FeGe$_2$ and
La$_2$Co$_3$ come from MAGNDATA entries 2.68 and 1.745, respectively~\cite{Gallego2016,Forsyth1964FeGe2,Gignoux1985LaCo}.
We performed noncollinear density-functional calculations without
spin-orbit coupling in VASP~\cite{Kresse1996PlaneWave}, using the
projector augmented-wave method~\cite{Blochl1994PAW,Kresse1999PAW}
and the Perdew--Burke--Ernzerhof generalized gradient
approximation~\cite{Perdew1996PBE}. With the atoms fixed at their experimental positions, we
constrained the directions of the Fe and Co moments to those of the
reported magnetic structures and allowed the magnitudes to relax
($\texttt{I\_CONSTRAINED\_M}=4$, $\texttt{LAMBDA}=2$)~\cite{Ma2015Constraint}.
The plane-wave cutoff was 600~eV and the Gaussian smearing width was
0.05~eV. The self-consistent calculations used $\mathbf k$ meshes of $5\times5\times6$
for FeGe$_2$ and $6\times3\times4$ for La$_2$Co$_3$.

\fi
\SMsubsection{S1.B}{Wannier Hamiltonians and spin-space-group symmetrization}
\ifx\SMitem\SMheading
We constructed spinor Hamiltonians with Wannier90~\cite{Pizzi2020Wannier}
on $6\times6\times7$ and $8\times4\times6$ meshes for FeGe$_2$ and
La$_2$Co$_3$, respectively. For FeGe$_2$ we retained five $d$ orbitals per Fe site
and one $s$ and three $p$ orbitals per Ge site. The four Fe and eight Ge
sites contribute 52 spatial orbitals, giving 104 basis states including spin. In La$_2$Co$_3$, the five $d$ orbitals on each of eight La and
twelve Co sites give 100 spatial orbitals and 200 spinor basis states.
We symmetrized each Wannier Hamiltonian using the operations of the
corresponding bulk SSG.

\fi
\SMsubsection{S1.C}{Surface spectral functions and quasiparticle interference}
\ifx\SMitem\SMheading
For both materials, we calculated the retarded surface Green's function
of the semi-infinite crystal using the iterative decimation method
implemented in WannierTools~\cite{Wu2018WannierTools,LopezSancho1985}. Both FeGe$_2$ surfaces, (001) and (110),
terminate on Ge, and La$_2$Co$_3$ (100) terminates on Co.
For the outermost magnetic repeat, the spectral weight $A$ and spin
polarization $P_\alpha$ at $(\mathbf k_\parallel,E)$ are
\[
 \rho_s=\frac{G_s^{R\dagger}-G_s^R}{2\pi i},\qquad
 A=\mathrm{Tr}\,\rho_s,\qquad
 P_\alpha=\frac{\mathrm{Tr}(\sigma_\alpha\rho_s)}{A}.
\]
Here $\sigma_\alpha$ is a Pauli matrix. For FeGe$_2$ the trace runs over both Fe
and Ge orbitals. For La$_2$Co$_3$ we used the symmetrized $d$ projections.
The Fermi-level maps were calculated with a half-width of 5~meV on a
$160\times160$ surface mesh.

For the FeGe$_2$ QPI maps we approximated the spin-resolved JDOS
$J_\pm(\mathbf q)$ by the periodic autocorrelation of
$F(\mathbf k_\parallel)A(1\pm P_x)/2$ at the Fermi level.
The vacuum filter was $F=\exp[-2z(\sqrt{\kappa^2+k_\parallel^2}-\kappa)]$,
with $z=7$~\AA\ and $\kappa=0.887$~\AA$^{-1}$ (a 3-eV barrier).
We plot $[J_+(\mathbf q)-J_-(\mathbf q)]/J_+(\mathbf 0)$ as a percentage.

\fi
\ifx\SMitem\SMheading\clearpage\fi
\SMsubsection{S1.D}{Layer-resolved linear response}
\ifx\SMitem\SMheading
We constructed nine- and eleven-plane La$_2$Co$_3$ (100) films by
cutting the bulk real-space Wannier Hamiltonian $H(\mathbf R)$ along
$a$. Both faces terminate on Co. We count the atomic planes from
the top face in steps of 1.2215~\AA.
For each pair of sites in the film we retained all hoppings with
their Wigner--Seitz image weights.
The atomic positions, on-site potentials, magnetic order, and chemical
potential were those of the bulk. Fourier transformation along $b$ and
$c$ gives the coupled film Hamiltonian $H_f(\mathbf k_\parallel)$.
In a Bloch convention that includes the intracell orbital positions,
the velocity vertex is $V_i=\partial H_f/\partial k_i=\hbar v_i$,
with $i=b,c$.

Let $T$ map the film states onto the La and Co $d$ orbitals. We
obtained $T$ from the symmetrized bulk projection amplitudes by
restricting both site indices to the film. In the atomic projection
basis, $\Pi_\ell$ selects all five $d$ orbitals and both spin states of
every atom on plane $\ell$. We used the following spin and spin-current
vertices.
\[
 \Pi_\ell=\sum_{r\in\ell}\sum_{m=1}^{5}\sum_{s\in\{\uparrow,\downarrow\}}
 |rms\rangle\langle rms|,\qquad
 S_\ell^\alpha=T^\dagger\Pi_\ell\frac{\sigma_\alpha}{2}T,\qquad
 Q_{\ell i}^\alpha=\tfrac12\{S_\ell^\alpha,V_i\}.
\]
The physical spin is $\hbar S_\ell^\alpha$. The field drives the whole
film through $V_j$. Only the measured spin density or spin current
carries a layer index, so the film eigenstates retain the
hybridization between planes. Summing over $\ell$ recovers the $d$-projected
response of the entire film.

We evaluated the zero-temperature dc Kubo--Bastin formula without
vertex corrections~\cite{Bastin1971,Bonbien2020}. For a measured
vertex $O$ and a uniform in-plane drive along $j$, define
\[
 {\cal R}_j[O]=\frac{1}{A_\parallel N_k}
 \sum_{\mathbf k_\parallel,m,n}
 \mathrm{Re}\!\left[O_{nm}(V_j)_{mn}
 (K^{\rm s}_{mn}+K^{\rm a}_{mn})\right],\qquad
 \chi^\alpha_{\ell j}=\frac{e\hbar}{2\pi}{\cal R}_j[S_\ell^\alpha],
 \qquad
 \sigma^\alpha_{\ell ij}=\frac{e}{2\pi}{\cal R}_j[Q_{\ell i}^\alpha].
\]
Here $-e$ is the electron charge and $A_\parallel$ is the in-plane cell
area. The sum includes all $N_k$ momenta and all pairs of film
eigenstates $m,n$, including $m=n$. We report sheet coefficients
without dividing by the film thickness.
For $g_m(y)=(\mu-\varepsilon_m+iy)^{-1}$ and $r_m=g_m(\Gamma)$,
the kernels symmetric and antisymmetric under exchange of the two
vertices are
\[
\begin{aligned}
 K^{\rm s}_{mn}&=-2\,\mathrm{Im}\,r_m\,\mathrm{Im}\,r_n,\\
 K^{\rm a}_{mn}&=-i\left\{\mathrm{Im}(r_m r_n^*)+
 \int_\Gamma^\infty dy\,\mathrm{Re}
 \left[g_m(y)g_n(y)\bigl(g_n(y)-g_m(y)\bigr)\right]\right\}.
\end{aligned}
\]
For both thicknesses we fixed $\mu$ at the bulk Fermi energy
of 9.2846~eV and used a constant half-width $\Gamma=0.100$~eV on a
$64\times64$ in-plane mesh. We evaluated the
vertical contour integral by 20-point Gauss--Legendre quadrature after
setting $y=\Gamma+(0.6~\mathrm{eV})t/(1-t)$ for $0<t<1$.
We used in-plane reflections to reduce the integration domain for the
allowed components. These reflections preserve each plane, so the two
faces were evaluated independently.

Under time reversal, spin and velocity are odd and spin current is even.
It follows that $K^{\rm s}$ gives $\chi^{(+)}$ and $\sigma^{(-)}$,
whereas $K^{\rm a}$ gives $\chi^{(-)}$ and $\sigma^{(+)}$.
The spatial decomposition in Table~\mainref{tab:transport}{I} requires a
separate step. For each time-reversal parity we calculate the response
for both choices of current and field directions and take the half-sum
and half-difference of $\sigma^\alpha_{\ell ij}$ and
$\sigma^\alpha_{\ell ji}$.

\fi

\ifx\SMitem\SMheading\clearpage\fi
\SMsection{S2}{Spin-space-group analysis of the two materials}
\ifx\SMitem\SMheading
We use the magnetic cells of MAGNDATA entries 2.68 and 1.745.
We list generators modulo magnetic translations, retaining only
in-plane translations at a surface.
We write $m_i$ for a reflection normal to $i$, $I$ for the identity, and
$\mathbf t_{ij}$ for the fractional translation by one half along
each of $i$ and $j$.
In $\{U\Vert R\mid\boldsymbol\tau\}$, $U$ acts on spin.
We omit zero translations and take $x,y,z$ along $a,b,c$.

Both bulk groups contain
$\Theta_{\mathbf t}=\{-I\Vert -I\mid\mathbf t\}$, time reversal
combined with inversion about $\mathbf t/2$. Since time reversal and inversion
each reverse momentum, their product fixes every $\mathbf k$.
The translations cancel when we square the operation, giving
$\Theta_{\mathbf t}^2=-1$ for spin-$1/2$ electrons. The two states of each
Kramers pair have opposite spin expectation values. Both coplanar
orders fall in the conventional antiferromagnetic class with zero net
moment and $D_k=0$.
A single surface and a normal electric field both break
$\Theta_{\mathbf t}$ because inversion reverses the normal.
Below, field classifications refer to the plane $k_\perp=0$ through
$\Gamma$. In each reduced group the generators still forbid a uniform
spin moment.

\fi
\SMsubsection{S2.A}{Bulk, surface, and normal-field symmetries of \texorpdfstring{FeGe$_2$}{FeGe2} (001) and (110)}
\ifx\SMitem\SMheading
For FeGe$_2$, let $\mathbf t=(1/2,1/2,1/2)$. The bulk group is
generated by $\Theta_{\mathbf t}$ and
\[
 M=\{m_z\Vert I\},\qquad
 A=\{C_{2x}\Vert I\mid\mathbf t\},\qquad
 C=\{I\Vert C_{4z}\},\qquad
 B=\{C_{2z}\Vert m_y\mid\mathbf t_{xy}\}.
\]
On (001), $G_{\rm S}=\langle M,C,B\rangle$ and
$G_{\rm E}=\langle M,C,B,A\rangle$. The half translation along $c$
excludes $A$ from the surface. Both the spin-only reflection $M$ and
$C^2$ send $\mathbf k_\parallel$ to $-\mathbf k_\parallel$.
Only $M$ reverses $s_z$, so $s_z=0$. The fourfold rotation
$C$ preserves $s_x,s_y$, whereas $B$ reverses both under
$k_y\to-k_y$. Both components are odd under reflection
across each axis and diagonal, with lowest harmonic
$k_xk_y(k_x^2-k_y^2)$. This gives the $(g,g)$ surface texture.
With a normal field, $A$ fixes momentum and reverses $s_y$, leaving only the
$g$ wave in $s_x$.

On (110), $A$ has a surface representative $A'$ with translation
$(1/2,-1/2,1/2)$, obtained by subtracting one lattice vector along $b$.
Both groups have the same generators modulo their respective translations,
\[
 M,\quad A',\quad
 \{C_{2y}\Vert m_{x-y}\mid(0,0,1/2)\},\quad
 \{C_{2y}\Vert m_z\},
\]
where $m_{x-y}$ interchanges $x$ and $y$. Only $s_x$ survives $A'$.
The last two generators both reverse $s_x$. The first reverses
$k_1$ along $[\bar 1 10]$, and the second reverses $k_2$ along $[001]$.
The leading term in both geometries is a single $d$ wave,
$s_x\propto k_1k_2$.

\fi
\SMsubsection{S2.B}{Bulk, surface, and normal-field symmetries of \texorpdfstring{La$_2$Co$_3$}{La2Co3} (100) and (001)}
\ifx\SMitem\SMheading
For La$_2$Co$_3$, the bulk generators are $\Theta_{\mathbf t_{xy}}$ and
\[
 M=\{m_y\Vert I\},\qquad
 A=\{C_{2y}\Vert I\mid\mathbf t_{xy}\},\qquad
 B=\{C_{2y}\Vert m_y\mid\mathbf t_{yz}\},\qquad
 C=\{C_{2x}\Vert m_z\mid\mathbf t_{yz}\}.
\]
On (100), $G_{\rm S}=\langle M,B,C\rangle$ and
$G_{\rm E}=\langle M,B,C,A\rangle$. The spin-only reflection $M$
makes $s_x,s_z$ even and $s_y$ odd under simultaneous reversal of
$k_b,k_c$. The product $BC$ reverses both momenta and flips $s_x,s_y$,
so $s_x=0$. The separate actions of $B$ and $C$ make $s_y$ even in $k_b$
and odd in $k_c$, whereas $s_z$ is odd in both. The leading surface
terms are $s_y\propto k_c$ and $s_z\propto k_bk_c$, giving
$(p,d)$. The half translation along $a$ in $A$ displaces the boundary.
A normal field retains $A$, which eliminates $s_z$ and leaves the
$p$ wave in $s_y$.

On (001) the translation in $A$ lies entirely in the surface plane.
Both groups retain $M$, $A$, and $\{C_{2z}\Vert m_x\}$.
The field group also retains $\{I\Vert m_y\mid\mathbf t_{xz}\}$.
In both cases only $s_y$ survives and its leading term is proportional
to $k_a$, giving a single $p$ wave.

\fi

\ifx\SMitem\SMheading\clearpage\fi
\SMsection{S3}{Surface spin textures of \texorpdfstring{FeGe$_2$}{FeGe2}}
\SMsubsection{S3.A}{Fermi-level maps of all three spin components on (001) and (110)}
\ifx\SMitem\SMheading
Figure~\ref{fig:fe-maps} extends the Fermi-level maps in
Fig.~\mainref{fig:fege2-surfaces}{2} to all three spin projections. On (001),
both $P_x$ and $P_y$ reverse sign across the two axes and the two
diagonals. Their peak magnitudes are 0.744 and 0.618, respectively. On (110), only $P_x$ is finite
($\max |P_x|=0.768$). It changes sign across both axes.
Symmetry forbids $P_z$ on (001) and both $P_y$ and $P_z$ on (110). Their magnitudes
stay below $10^{-13}$ over the entire mesh. The two $g$-wave
components on (001) and the single $d$-wave component on (110)
agree with the predictions of Sec.~\hyperref[sm:S2.A]{S2.A}.

\begin{figure*}[!ht]
\centering
\includegraphics[width=\linewidth]{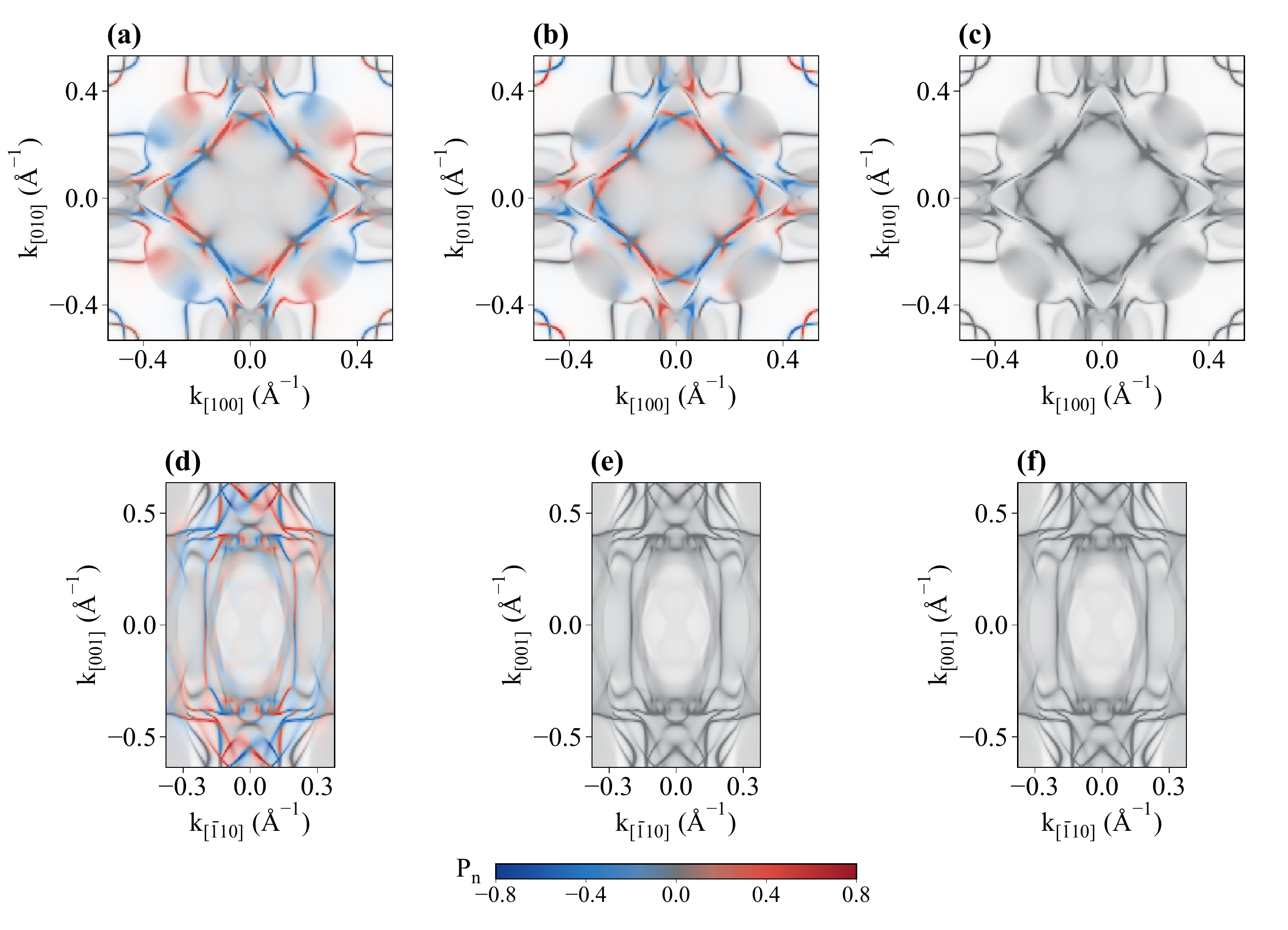}
\caption{Fermi-level spin polarization of Ge-terminated FeGe$_2$
on the (001) surface (a--c) and the (110) surface (d--f).
The columns refer to the same
crystallographic spin directions $[100]$, $[010]$, and $[001]$ on
both facets. The in-plane momentum axes run along $[100]$ and
$[010]$ on (001) and $[\bar 1 10]$ and $[001]$ on (110).
All six panels use the same color scale from $-0.8$ to $0.8$.
Opacity increases with the spectral weight of the outermost magnetic
repeat. Gray contours in (c), (e), and (f) mark finite spectral weight
with vanishing spin polarization along the indicated axis.}
\label{fig:fe-maps}
\end{figure*}

\fi

\ifx\SMitem\SMheading\clearpage\fi
\SMsection{S4}{Layer-resolved transport in \texorpdfstring{La$_2$Co$_3$}{La2Co3} (100) films}
\SMsubsection{S4.A}{Symmetry constraints on the in-plane Edelstein and spin conductivity tensors}
\ifx\SMitem\SMheading
The three generators $M$, $B$, and $C$ of the (100) surface group
in Sec.~\hyperref[sm:S2.B]{S2.B} preserve each atomic plane.
Under the two unitary operations $(B,C)$ the polar indices $b$ and $c$
have signs $(-,+)$ and $(+,-)$, respectively. The spin indices
$x,y,z$ have signs $(-,+)$, $(+,-)$, and $(-,-)$.
An Edelstein coefficient can be finite only when the spin and field
indices have matching signs. This leaves $x$ for a field along $b$
and $y$ for a field along $c$. In the spin conductivity, the two
polar indices together carry signs $(+,+)$ for $bb,cc$
and $(-,-)$ for $bc,cb$. Only the off-diagonal pair with $z$ polarization
survives.

The antiunitary spin reflection $M$ reverses $s_y$ and preserves
$s_x,s_z$. The extra factor $\det U=-1$ for the $\mathcal T$-even
tensors in Table~\mainref{tab:transport}{I} then selects the parity
of each allowed component. Taking the rows to label spin $(x,y,z)$ and the columns to label the field
$(b,c)$, we obtain
\[
 \chi_\ell^{(+)}=\begin{pmatrix}
 0&0\\0&\chi_{\ell c}^{y,(+)}\\0&0
 \end{pmatrix},\qquad
 \chi_\ell^{(-)}=\begin{pmatrix}
 \chi_{\ell b}^{x,(-)}&0\\0&0\\0&0
 \end{pmatrix}.
\]
For the spin conductivity, the rows label the current direction and
the columns the field direction, both in the order $(b,c)$. We find
\[
 \sigma_\ell^{\alpha,(+)}=0\quad(\alpha=x,y,z),\qquad
 \sigma_\ell^{x,(-)}=\sigma_\ell^{y,(-)}=0,\qquad
 \sigma_\ell^{z,(-)}=
 \begin{pmatrix}
 0&S_\ell+A_\ell\\ S_\ell-A_\ell&0
 \end{pmatrix}.
\]
Here $S_\ell=\sigma_{\ell(bc)}^{z,(-)}$ and
$A_\ell=\sigma_{\ell[bc]}^{z,(-)}$ are the half-sum and half-difference
of the $bc$ and $cb$ responses, respectively. The two coefficients
$\chi_{\ell c}^{y,(+)}$ and $S_\ell$ transform like the leading
harmonics $k_c$ and $k_bk_c$, respectively. The other two allowed coefficients have different tensor symmetries.

\fi
\SMsubsection{S4.B}{Relations between opposite layers in nine- and eleven-plane films}
\ifx\SMitem\SMheading
In both Co-terminated films the operation that exchanges planes
$\ell$ and $\bar\ell=N+1-\ell$ has spatial part $-I$.
In the bulk coordinates of Sec.~\hyperref[sm:S2.B]{S2.B}, the two
operations are represented modulo magnetic translations by
\[
 g_{11}=\{I\Vert -I\},\qquad
 g_9=\{C_{2y}\Vert -I\mid\mathbf t_{xy}\}.
\]
Under inversion each polar index contributes a minus sign.
The Edelstein coefficients have one such index and change sign in the
eleven-plane film. The spin conductivities have two and retain their sign. In the nine-plane film the additional $C_{2y}$ reverses
$s_x$ and $s_z$, changing three of the four layer relations. Using the
same crystal axes for both faces, we obtain
\[
\begin{array}{c|cccc}
 &\chi_{\ell c}^{y,(+)}&\chi_{\ell b}^{x,(-)}&S_\ell&A_\ell\\ \hline
 N=11&-&-&+&+\\
 N=9 &-&+&-&-
\end{array}
\]
A minus sign denotes $T_{\bar\ell}=-T_\ell$ and forces the central
plane to have zero response. A plus sign denotes $T_{\bar\ell}=T_\ell$
and allows a finite central contribution.

\fi
\ifx\SMitem\SMheading\clearpage\fi
\SMsubsection{S4.C}{Layer profiles of the four independent response coefficients}
\ifx\SMitem\SMheading
We calculated the four coefficients in Fig.~\ref{fig:la-all} independently
on the two sides of each film. As predicted in Sec.~\hyperref[sm:S4.B]{S4.B},
the $\mathcal T$-odd Edelstein response changes sign between paired
planes in the eleven-plane film but retains its sign in the nine-plane
film [panels (c,d)].

\begin{figure*}[!ht]
\centering
\includegraphics[width=0.94\linewidth,height=0.76\textheight,keepaspectratio]{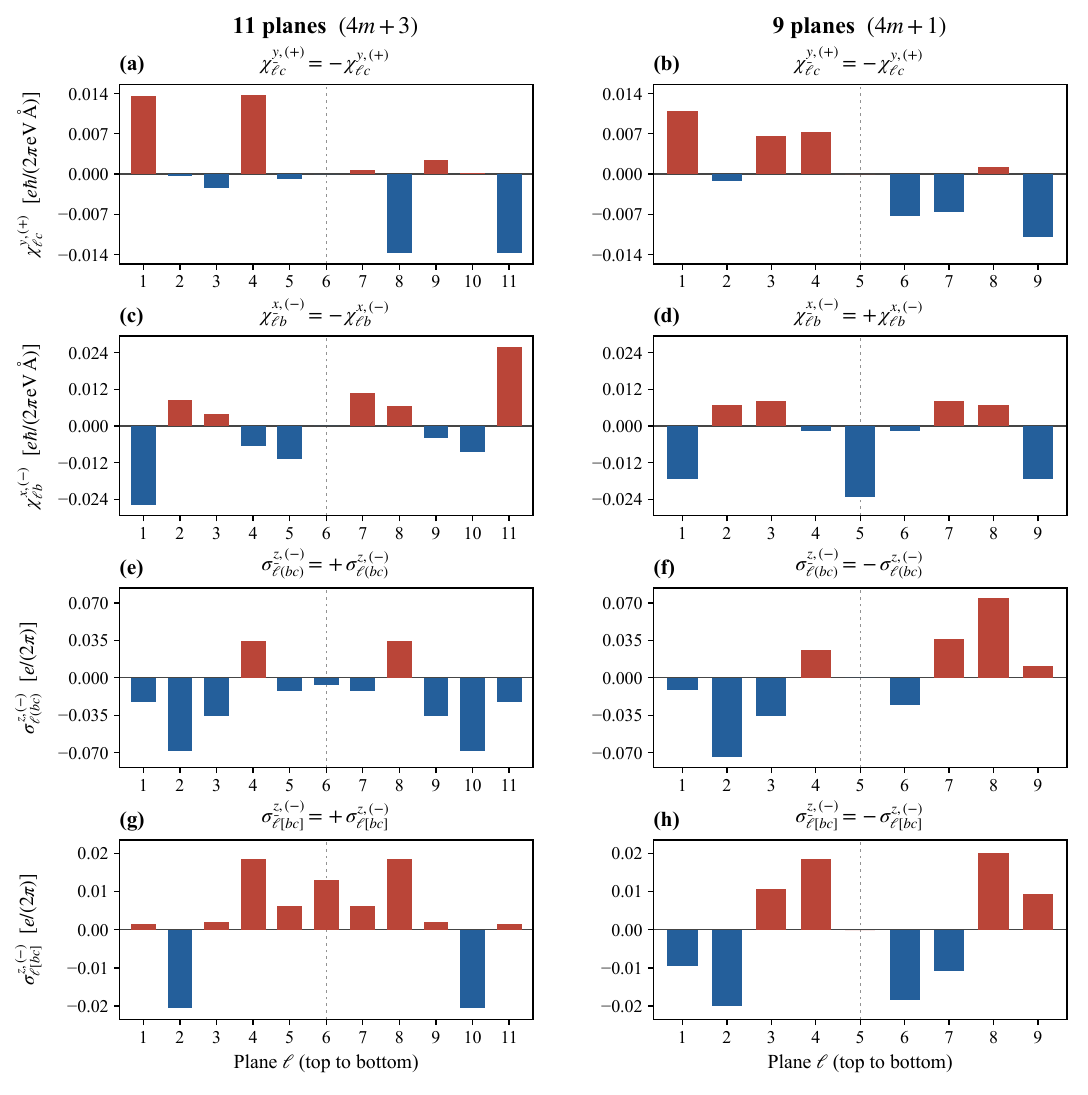}
\caption{Layer-resolved response of Co-terminated La$_2$Co$_3$ (100)
films with eleven (left) and nine (right) atomic planes. From top to
bottom, the rows show the $\mathcal T$-even and $\mathcal T$-odd
Edelstein coefficients and the spatially symmetric and antisymmetric
parts of the $\mathcal T$-odd spin conductivity. The first and third
rows correspond to the $p$- and $d$-wave channels in
Fig.~\mainref{fig:la2co3-transport}{3}. Layers are numbered from the top
Co plane. Dotted lines mark the central planes. Red denotes positive values
and blue negative values. The two panels in each row share a vertical scale.}
\label{fig:la-all}
\end{figure*}

\fi

\ifx\SMitem\SMheading\clearpage\fi
\SMsection{S5}{Complete high-throughput classification of MAGNDATA structures}
\ifx\SMitem\SMheading
\input{supplement/table_s1.tex}
\fi

\par\addvspace{15pt}\noindent\bfseries
\hyperref[sm:refs]{References}\dotfill\pageref{sm:refs}\par
\clearpage
\endgroup
\let\SMitem\SMheading

\clearpage
\phantomsection\label{sm:refs}
\begin{center}\large\bfseries References\end{center}
\ifdefined\SMstandalone
  \bibliography{references}
\else
  \SMcombinedrefs
\fi

\fi

\end{document}